\documentclass[aps,prd,reprint,amsmath,amssymb,superscriptaddress,floatfix]{revtex4-2}
\usepackage{graphicx}
\DeclareGraphicsExtensions{.eps}
\usepackage[hidelinks]{hyperref}
\begin{document}
\title{Critical Scaling Laws for Neutron-Star Twins and Binary Tides}
\author{Hisham Anwer}
\email{hisham@cantab.net}
\affiliation{Physics Program, School of Science, Zewail City of Science, Technology and Innovation, Giza, Egypt}
\affiliation{Physics Department, Faculty of Science, Cairo University, Giza, Egypt}
\begin{abstract}
As neutron-star twins emerge, their coexistence mass interval narrows faster than their tidal contrast fades. Near a regular cubic onset, we derive a mass width proportional to $D^3$ and an integrated binary tidal contrast proportional to $D^4$ at fixed chirp mass, where $D$ is the midpoint radius separation. Radius and tidal contrasts share a limiting distribution. A fraction $\sin(3\arccos f)$ of the mass-ratio interval retains at least $f$ times the midpoint contrast for $\sqrt{3}/2\le f\le1$. Three stellar families approach the predicted $81.5\%$ at $f=0.95$. Under regularity assumptions, twins can form locally at fixed radii and any finite list of static electric tides of selected heavier stars. We match radii and quadrupolar tides at three masses on two sequences. Near $1.21\,M_\odot$ one supports twins separated by $691\,\mathrm{m}$ and the other a single stable star under rapid conversion. At the chirp mass of GW170817 and a mass ratio of 0.78672, the twins yield effective tidal deformabilities of 401 and 604. Both predictions are consistent with the reported low-spin $90\%$ marginal credible interval, illustrating how distinct stable stellar configurations can remain compatible with the same gravitational-wave tidal constraint.
\end{abstract}
\maketitle
\setlength{\textfloatsep}{9pt plus 2pt minus 2pt}\setlength{\floatsep}{8pt plus 2pt minus 2pt}

A single equation of state can predict two distinct effective tidal deformabilities for a binary with fixed component masses. The distinction arises when one component admits two stable configurations of equal mass and different radii. These neutron-star twins link radial stability to radii inferred from X-rays and tidal deformabilities inferred from gravitational waves \cite{salmi,j0437,gw,skin}. Twins arise when softening of dense matter destabilizes a sequence and subsequent stiffening restores stability on a second branch \cite{glend,alford}. The density jump at a sharp transition \cite{seidov,lindblom}, the conversion rate \cite{pereira} and the width of a mixed phase \cite{ayr,mixed} influence the resulting branches. These transitions also leave an imprint on binary tides \cite{christ,han,fractional}.

A massive star samples the pressures that govern the stability of lighter stars. Lindblom established how a complete mass--radius relation encodes the equation of state and developed a reconstruction from binary data \cite{inverse,invbin}. With finite data, distinct interiors can yield similar observables \cite{masq}. Analyses of neutron-star observations have allowed both smooth crossovers and sharp transitions \cite{essick,kom}. Raithel and Most found nearly identical tides over a range of masses for stars differing in radius by up to $500\,\mathrm{m}$ \cite{most,raithel}. Zhang et al.\ constructed smooth equations of state sharing $M,R,\Lambda_2$ at one mass \cite{zhang}.

The number of stable neutron-star configurations at a given mass can change while the radii and tidal deformabilities at several higher masses remain fixed. We demonstrate this by constructing two relativistic stellar sequences with matching radii and quadrupolar tidal deformabilities at $1.4$, $1.8$ and $1.9\,M_\odot$. Across 101 sampled masses in this range, the radii differ by at most $12.3\,\mathrm{m}$. Near $1.21\,M_\odot$, however, radial stability calculations reveal a single stable configuration on one sequence and twins separated by $691\,\mathrm{m}$ on the other. A stationary inflection of the mass curve links the width of the coexistence interval to the radius separation and binary tidal contrast. At onset the leading variation of mass with central pressure is cubic, whereas radius and tidal deformability generally vary linearly. From this difference we derive the critical exponents and a common limiting distribution for both contrasts. The equation of state determines their amplitudes, while the cubic geometry fixes their normalized profile.

\begin{figure}[t]
\centering
\includegraphics[width=.91\columnwidth]{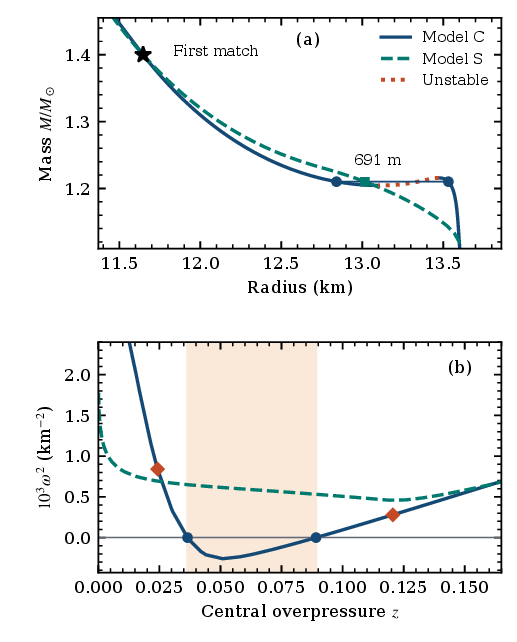}
\caption{Reference match at $1.4\,M_\odot$ (star). (a) Circles mark the stable twins of the continuous model C and the square the unique prediction of the sharp model S at the same mass. The dotted branch is unstable. (b) Lowest radial roots found in the scan. Diamonds identify the twins. The shaded interval separates the neutral points of C.}
\label{branches}
\end{figure}

\emph{Formation of stable branches.}~A continuous density profile can support twins. We compare a continuous profile (C) and a sharp density jump (S) with a common envelope (Fig.~\ref{branches}). We use $G_{\rm N}=c=1$.
At pressure $p_t$ the common envelope reaches energy density $\epsilon_t$. Define
\begin{equation}
 u=\frac{p-p_t}{\epsilon_t},\quad z=\frac{p_c-p_t}{\epsilon_t},\quad
 \eta=\frac{p_t}{\epsilon_t},\quad \mathcal{E}=\frac{\epsilon}{\epsilon_t},
\end{equation}
where $p_c$ is the central pressure. The parent configuration at $z=0$ has mass $M_t$. Up to its first matched central pressure the continuous model C has
\begin{align}
 \mathcal{E}_{\rm C}(u)&=1+u/s+J\phi(u/b),\\
 \phi(x)&=\begin{cases}3x^2-2x^3,&0\le x\le1,\\1,&x>1.\end{cases}
\end{align}
The density rise $J$ extends over a pressure interval $b\epsilon_t$. We measure its strength by $d=J-j_s$, using the Seidov threshold $j_s=(1+3\eta)/2$ for a sharp transition as a reference \cite{seidov}. Our piecewise polytropic envelope \cite{read} gives $\eta=0.09068$ at $M_t=1.12\,M_\odot$. With $s=0.90$, $b=0.54\eta$ and $d=0.32$, the minimum squared sound speed is $(s^{-1}+3J/2b)^{-1}=0.03290$. Model S has a density jump $j\epsilon_t$ at $p_t$. Its squared sound speed is $v$ up to $u=0.12$ and 0.90 up to the first matched center $z_f$. Matching $M,R,\Lambda_2$ to C at $1.4\,M_\odot$ gives
\begin{equation}
 (j,v,z_f)=(0.299633,0.140242,0.346987).
\end{equation}
\emph{Sequential matching.}~Successively higher pressures allow each earlier match to persist. Above the first matched centers we add one slope increment per model and target mass to $d\mathcal E/du=1.015$. We solve for both increments and both central pressures by fixing the two masses and equating radii and tides. We developed TWIN-NS \cite{twin} to construct the matches and compute radial modes. Separate pressure and log-pressure integrations give fractional differences below $5\times10^{-10}$ in $M,R,\Lambda_2$ at all three reference matches (Table~\ref{match}).

\begin{table}[tb]
\caption{Common masses, radii and quadrupolar tides with the reference (upper) and modified (lower) envelopes. The last two columns give radial frequencies in kHz, excluded from the fit.}\label{match}
\begin{ruledtabular}
\begin{tabular}{ccccc}
$M/M_\odot$&$R$ (km)&$\Lambda_2$&$f_{0,\rm C}$&$f_{0,\rm S}$\\\hline
1.40&11.64659&201.088&2.236&2.166\\
1.80&10.65061&19.9746&2.983&2.929\\
1.90&10.38925&10.8619&2.673&2.647\\\hline
1.55136&12.67689&197.593&2.209&2.143\\
2.02136&11.78315&19.6773&2.777&2.724\\
2.13666&11.52870&10.7216&2.447&2.422\\
\end{tabular}
\end{ruledtabular}
\end{table}

\emph{Radial stability.}~The fundamental radial mode identifies the loss and recovery of stability. We solve the relativistic pulsation equations with equilibrium adiabatic derivatives, regular central displacement and vanishing surface Lagrangian pressure perturbation $\Pi$. At the sharp interface in S we assume rapid conversion, matching $\Pi$ and $\xi-\Pi/(rp')$, with $\xi$ the relative radial displacement \cite{pereira}. In C we find that the lowest resolved eigenvalue crosses zero at $z=0.036505$ and $0.089104$, bracketing the decreasing mass segment. Thus the interval
\begin{equation}
 1.204414<M/M_\odot<1.215803
\end{equation}
admits twins. At the midpoint, their radii are 13.532 and $12.841\,\mathrm{km}$ and their tides are 1640 and 1028. Model S gives $13.017\,\mathrm{km}$ and 1163 at this mass. For subcritical S, a 1001-point scan over $10^{-5}\le z\le3.88$ gives one rising branch up to $z\simeq3.52$ and one solution there at the twin mass. The lowest sampled roots are positive from $z=0.0243$ to 3.468.

\emph{Mass dependence of the contrast.}~The largest offsets between $1.4$ and $1.9\,M_\odot$ occur at $1.455\,M_\odot$ on a $0.005\,M_\odot$ grid ($12.27\,\mathrm{m}$ and $0.938\%$). At $1.25\,M_\odot$ they grow to $150\,\mathrm{m}$ and $11.16\%$. Extrapolation to $2\,M_\odot$ gives $44.9\,\mathrm{m}$ and $4.77\%$. Six refits preserve the matches within $10^{-9}$ and the turning-point counts. At the matched masses the octupolar tides differ by 607--1214 parts per million.

\emph{Binary consequence.}~Exchanging twins changes the inspiral tide at fixed component masses. For $q=m_2/m_1\le1$ and chirp mass $\mathcal M$, the lighter mass is $m_2=\mathcal M q^{2/5}(1+q)^{1/5}$. With the heavier star unchanged, the absolute split in the leading effective tidal deformability is \cite{wade}
\begin{equation}
 G(q)=|\Delta\widetilde\Lambda|=w(q)|\Delta\Lambda_2(m_2)|,
 \quad w(q)=\frac{16(q+12)q^4}{13(1+q)^5}.
\end{equation}
At the source chirp mass of GW170817, $\mathcal M=1.186\,M_\odot$ \cite{gw}, the lighter star samples the reference twins for $0.77915<q<0.79432$. At $q=0.78672$, changing only its branch raises $\widetilde\Lambda$ from 401 to 604 in C. Model S gives 446. The published low-spin 90\% marginal ranges include this interval in $q$ ($0.73$--$1.00$) and all three tides (highest posterior density interval $70$--$720$). Testing a branch at fixed masses requires the joint likelihood.

\emph{Scaling near twin onset.}~A second stable branch emerges when a maximum and a minimum form together on the mass curve. Let $\mu=M/M_\odot$ depend smoothly on a central pressure coordinate $z$ and a parameter $d$ controlling the softening. At a stationary inflection $(z_*,d_*)$ assume $\mu_z=\mu_{zz}=0$, $\chi=\mu_{zd}<0$ and $T=\mu_{zzz}>0$. For $x=z-z_*$ and $\lambda=d-d_*$ with $x=O(\sqrt{|\lambda|})$,
\begin{equation}
 \mu(z,d)-\mu(z_*,d)=\chi\lambda x+Tx^3/6+o(|\lambda|^{3/2}).
\end{equation}
We assume an initially stable barotrope with a single radial mode changing stability at each simple turn, and no other branch in the mass interval considered. For $\lambda<0$ the sequence rises locally. For $\lambda>0$ the two extrema lie at $x\simeq\mp h$, where $h=\sqrt{-2\chi\lambda/T}$. Their mass difference is $\Delta\mu\simeq 2Th^3/3$. At the midpoint in mass the two outer roots lie at $x\simeq\pm\sqrt{3}h$. Thus for $Q=R$ or $\Lambda_2$ with nonzero $Q_z$ at the inflection the absolute midpoint contrast satisfies
\begin{equation}\label{law}
 \Delta Q\simeq 2\sqrt{3}\,|Q_z|_*
 \left(\frac{3\Delta\mu}{2T}\right)^{1/3}.
\end{equation}
Here $Q_z|_*$ is the derivative with respect to central overpressure at fixed $d$ evaluated at the inflection. For C before the high-pressure modifications, $d_*\simeq0.173426$, $T\simeq1955$ and $R_z|_*\simeq-6.43$ km. Thus the midpoint separation $D$ approaches $2.04\,{\rm km}\,(\Delta\mu)^{1/3}$. Extrapolation to the wide interval gives $459\,\mathrm{m}$ against $691\,\mathrm{m}$ from the full solution.

\begin{figure}[tb]
\centering
\includegraphics[width=.91\columnwidth]{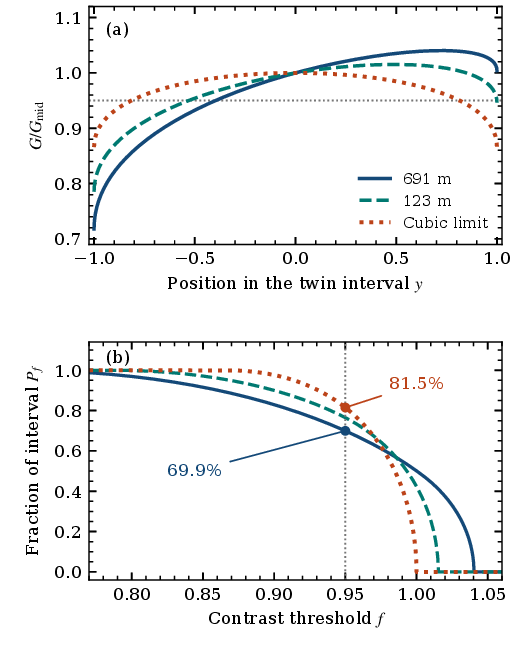}
\caption{Tidal contrast at $\mathcal M=1.186\,M_\odot$. (a) Model C at two radius separations and the cubic limit. (b) Fraction of the mass-ratio interval above each threshold. At $f=0.95$ the limit gives $81.5\%$, compared with $69.9\%$ for the wide pair.}
\label{area}
\end{figure}

\emph{Distribution of the tidal contrast.}~As twins emerge, most of the shrinking mass-ratio interval retains nearly the full midpoint contrast. At fixed chirp mass let $q_\pm$ correspond to the twin mass limits, $\Delta q=q_+-q_-$ and $G_{\rm mid}$ denote the split at the midpoint in mass. Assume $0<q_*<1$ at onset and nonzero tidal and radius slopes. Put $y=2(\mu-\mu_{\rm mid})/\Delta\mu$ and $t=x/h$. Dividing the local mass curve by its half-width gives $t^3-3t=2y$ to leading order. Writing $\theta=\arccos(y)/3$, the two stable roots are
\begin{equation}
 t_+=2\cos\theta,\quad t_-=2\cos(\theta+2\pi/3).
\end{equation}
For any smooth stellar quantity $Q$ with $Q_z|_*\ne0$, its branch separation is $h|Q_z|_*(t_+-t_-)+o(h)$. The binary weight $w(q)$ is smooth and nonzero at $q_*$. Dividing by the midpoint separation therefore removes both the stellar slope and the binary weight,
\begin{equation}
 \frac{G(q)}{G_{\rm mid}}\longrightarrow F(y)
 =\frac{t_+-t_-}{2\sqrt3}
 =\cos\!\left(\tfrac13\arcsin y\right).
\end{equation}
The profile falls from unity at the midpoint to $\sqrt3/2$ at either edge. Since $dq/d\mu$ is smooth and positive, $dq/\Delta q\to dy/2$. For $\sqrt3/2\le f\le1$, $F(y)\ge f$ precisely when $|y|\le\sin(3\arccos f)$. Thus
\begin{equation}\label{fraction}
 P_f\equiv\frac{1}{\Delta q}\int_{q_-}^{q_+}
 {\bf1}_{G\ge fG_{\rm mid}}\,dq\longrightarrow\sin(3\arccos f).
\end{equation}

At $f=0.95$ this gives $81.50\%$. The fraction measures the available range in $q$, independent of branch occupation or detector sensitivity. Integrating the profile yields the mean contrast. With $\mathcal A=\int_{q_-}^{q_+}G(q)\,dq$ and $C_Q$ the coefficient in Eq.~(\ref{law}),
\begin{align}
 \mathcal S\equiv\frac{\mathcal A}{\Delta q\,G_{\rm mid}}
 &\longrightarrow\tfrac12\int_{-1}^1 F(y)\,dy=\frac{27}{16\sqrt3},\\
 \mathcal A&\sim\frac{27}{16\sqrt3}
 \left.\frac{dq}{d\mu}\right|_*w(q_*)\frac{C_\Lambda}{C_R^4}D^4 .
\end{align}
The normalized mean is insensitive to the leading asymmetry of the profile. For a smooth onset the first correction is odd in $y$, so its integral vanishes and $\mathcal S-27/(16\sqrt3)=O(D^2)$. At an interior threshold the two crossings shift equally to first order, preserving their separation.

\emph{Tests across stellar families.}~The common limiting law can be tested independently with radii and tides. At the narrowest intervals tested in C, SLy and AP4 \cite{read}, the tidal fractions $P_{0.95}$ are 0.81443, 0.81451 and 0.81448. The corresponding radius fractions are 0.81433, 0.81441 and 0.81439. All three tidal means give $\mathcal S=0.97428$. For the $691\,\mathrm{m}$ twins, $P_{0.95}$ falls to 0.69939 for tides (Fig.~\ref{area}) and 0.64378 for radii. The tidal mean remains at 0.97310. Using the computed width and midpoint contrast, $\widehat{\mathcal A}=27\Delta q\,G_{\rm mid}/(16\sqrt3)$ reconstructs the integral to within $0.122\%$ in 26 cases. For the wide pair it gives 2.9934 against 2.9898 by quadrature. Extrapolating the onset amplitude $50.8(D/{\rm km})^4$ gives 11.58, a factor of 3.87 above the numerical integral. The normalized shape approaches its limit faster than the amplitude in this family.

\emph{Matching a finite set of tides.}~A second stable branch can emerge locally while the masses, radii and any finite list of static electric tides of selected heavier stars remain fixed. Order those stable stars by central pressure above the emerging turns. Assume smooth dependence and freedom to vary the barotrope near each center within strict causal margins.

Each electric multipole samples a different radial moment of a localized density change. For a smooth variation $g(r/a)$ at fixed pressure inside a central ball of radius $a$, set $I_n=\int_0^1 t^n g(t)\,dt$. The enclosed mass selects $I_2$. The regular metric perturbation $H_l$ has $y_l=rH_l'/H_l$ and \cite{hind,dn}
\begin{equation}
 \delta y_l(a)=-\frac{(2l+1)I_{2l}}{\epsilon_c/3+p_c}+O(a^2).
\end{equation}
Distinct powers give independent variations on ordered shells. Central pressure supplies the remaining degree of freedom. Regular propagation and vacuum matching preserve the rank. Each group of shells lies at pressures above the central pressures of earlier stars, so the full derivative is block triangular. The implicit function theorem gives the local result. Its neighborhood may shrink as measurements are added.

\emph{Sensitivity to additional data.}~Near twin formation, the twin radii separate faster than the observables of heavier stars change. For models at $d_*\pm\delta$ with common targets, smooth dependence bounds changes in radius and each fixed electric tide by $O(\delta)=O(D^2)$ on compact heavier mass intervals away from turns. We also constructed a separate smooth pair matching $R,\Lambda_2,\Lambda_3$ at $1.4$, $1.6$ and $1.85\,M_\odot$. Its twins span $2.82\times10^{-5}\,M_\odot$ and differ by $61\,\mathrm{m}$ at the midpoint. The attainable separation depends on the chosen profiles.

\emph{Observational constraints.}~The reference maxima are $2.024$ and $2.017\,M_\odot$. Radii near $9.9\,\mathrm{km}$ at $2\,M_\odot$ lie below the interval inferred for PSR J0740+6620 \cite{salmi}. The envelope pressure near saturation exceeds the range in Ref.~\cite{oertel}. Changing the common envelope and density scale preserves three matches at shifted masses, raises both maxima above $2.27\,M_\odot$ and gives $368\,\mathrm{m}$ twins. For these twins the midpoint predictions of 780 and 931 at the same chirp mass exceed the GW170817 marginal interval. The constructed sequences isolate the question of uniqueness. Joint nuclear and astronomical constraints can suppress twins \cite{blom}.

\emph{Conclusion.}~The same critical geometry governs the emergence of stable neutron-star twins and their imprint on binary tides. Near a regular cubic onset, the mass-ratio interval at fixed chirp mass scales as $D^3$, the midpoint tidal contrast as $D$, and its integral as $D^4$. Relativistic calculations across three stellar families recover a common limiting distribution for radius and tidal contrasts. In this limit, $81.5\%$ of the interval retains at least $95\%$ of the midpoint contrast.

We establish locally that a second stable branch can emerge while radii and any finite list of static electric tides remain fixed at selected higher masses. In our reference example, two sequences agree in radius and quadrupolar tide at three masses, yet only one supports twins separated by $691\,\mathrm{m}$ near $1.21\,M_\odot$.

At the chirp mass of GW170817 and $q=0.78672$, the two branches yield effective tidal deformabilities of 401 and 604, both consistent with the reported low-spin $90\%$ marginal credible interval \cite{gw}. The scaling laws explain how a large contrast within a narrow mass interval can contribute little to a broad average. For gravitational-wave surveys \cite{population}, the interval follows curves of constant lighter-star mass. Extending gravitational-wave and X-ray measurements toward twin onset can therefore reveal branch structure that even exact measurements at selected higher masses leave undetermined.

\end{document}